\documentclass[10pt, conference]{IEEEtran}
\IEEEoverridecommandlockouts
\usepackage{cite}
\usepackage{enumitem}
\usepackage{amsmath,amssymb,amsfonts}
\usepackage{array}
\usepackage{graphicx}
\usepackage{textcomp}
\usepackage{balance}
\usepackage{tabularx}
\usepackage{xcolor}
\usepackage{url}
\usepackage{multirow}
\usepackage{booktabs}
\usepackage{makecell}
\usepackage{threeparttable}
\newcommand{\sym}[1]{\ifmmode^{#1}\else\(^{#1}\)\fi}
\def\BibTeX{{\rm B\kern-.05em{\sc i\kern-.025em b}\kern-.08em
    T\kern-.1667em\lower.7ex\hbox{E}\kern-.125emX}}
\begin{document}

\title{How Multidimensional Support Environments Shape Students' Contributions in OSS Summer Programs}

\author{
\IEEEauthorblockN{
Xin Tan\IEEEauthorrefmark{1}\textsuperscript{*},
Wenyu Deng\IEEEauthorrefmark{2}\textsuperscript{*},
Yuxia Zhang\IEEEauthorrefmark{3},
Minghui Zhou\IEEEauthorrefmark{4}\textsuperscript{\dag}
}
\IEEEauthorblockA{
\IEEEauthorrefmark{1}\textit{School of Computer Science \& Engineering,
Beihang University, Beijing, China}\\
\IEEEauthorrefmark{2}\textit{College of Computer Science,
Beijing University of Technology, Beijing, China}\\
\IEEEauthorrefmark{3}\textit{School of Computer Science \& Technology,
Beijing Institute of Technology, Beijing, China}\\
\IEEEauthorrefmark{4}\textit{School of Computer Science,
Peking University, Beijing, China}
}
\IEEEauthorblockA{
xintan@buaa.edu.cn,
wenyuuu@emails.bjut.edu.cn\\
yuxiazh@bit.edu.cn,
zhmh@pku.edu.cn
}
\thanks{\textsuperscript{*}Xin Tan and Wenyu Deng contributed equally to this work.}
\thanks{\textsuperscript{\dag}Corresponding author: Minghui Zhou
(zhmh@pku.edu.cn).}
}

\maketitle

\begin{abstract}

Open Source Software (OSS) summer programs provide an important pathway for onboarding students into real-world software development. Unlike traditional software engineering education, participants receive support from multiple stakeholders, including program organizers, schools, and OSS communities. However, the relationships between these support systems and students’ onboarding outcomes remain poorly understood.
To address this gap, we integrate Organizational Socialization Theory (OST) and Social Cognitive Theory (SCT) to examine the associations among multidimensional support, OSS self-efficacy, and onboarding outcomes. We conduct a sequential explanatory mixed-methods study involving 149 computing students from six OSS summer programs. Quantitatively, Partial Least Squares Structural Equation Modeling (PLS-SEM) indicates that community support is positively associated with OSS self-efficacy, which, in turn, is positively associated with both contribution activity and perceived learning. In contrast, neither program support nor school support shows significant associations with OSS self-efficacy or onboarding outcomes.
Qualitative analysis suggests that participants perceived community support as embedded in everyday development activities, whereas program and school support were often described as procedural or disconnected from OSS practice.
Overall, our findings suggest that support embedded in day-to-day OSS development is more strongly associated with student onboarding than the formal institutional support currently implemented in OSS summer programs. This study provides a theoretically grounded understanding of the relationships among multidimensional support, OSS self-efficacy, and onboarding outcomes, offering implications for designing more effective onboarding and mentorship practices in OSS programs.

\end{abstract}


\section{Introduction}
Open Source Software (OSS) has evolved from a niche collaborative model into a cornerstone of modern software engineering practice, education, and workforce development \cite{pinto2019training}. To bridge the gap between academic learning and real-world software development, various ``Summer of Code'' programs, such as Google Summer of Code (GSoC) \cite{google_gsoc}, Open Source Promotion Plan (OSPP) \cite{ospp}, and GitLink Code Camp (GLCC) \cite{glcc}, have emerged as an important pathway for students to engage in authentic OSS projects \cite{silva2020google}. Unlike casual OSS participation, these programs are characterized by structured mentorship, competitive selection processes, strict timelines, and clearly defined project deliverables. Participants are expected not only to learn about OSS development, but also to produce tangible outcomes, such as merged pull requests (PRs) and completed project milestones, within a relatively short period. Understanding what enables students to succeed in such intensive contribution environments is therefore increasingly important for OSS communities, educators, and program organizers seeking to cultivate future OSS contributors.

Despite the growing prominence of OSS summer programs, our understanding of the factors that shape student success remains limited. Existing OSS research has extensively examined developers’ motivations, barriers to participation, onboarding experiences, and newcomer retention \cite{von2012carrots,lakhani2003hackers,steinmacher2015social,balali2018newcomers,santos2025exploring}. Studies focusing specifically on Summer of Code programs have primarily investigated post-program retention \cite{schilling2012will}, demographic diversity \cite{mota2021google}, and mentor--mentee matching characteristics \cite{tan2023understanding}. While these studies provide valuable insights into who participates and who remains active after the program, they offer limited understanding of how participants successfully navigate the intensive contribution process itself. As a result, the program period often remains a ``black box'' between student selection and eventual outcomes.

A second limitation concerns the distinction between participation intention and contribution capability. Research on OSS participation frequently emphasizes motivational factors, implicitly assuming that motivated students will become productive contributors. However, the intention--behavior gap in social psychology suggests that intention alone does not guarantee successful action \cite{webb2006does}. This distinction is particularly salient in Summer of Code programs, where participants have already demonstrated substantial motivation by applying for and being accepted into highly competitive programs. Nevertheless, many participants still struggle to complete tasks, merge PRs, or satisfy project requirements. These observations suggest that beyond motivation, students must develop the confidence and capability necessary to perform complex technical and collaborative activities in OSS environments. Drawing on Social Cognitive Theory (SCT), we argue that \textit{OSS self-efficacy}---an individual's belief in their ability to successfully perform OSS-related tasks---constitutes a critical psychological mechanism that enables students to transform motivation into meaningful contribution outcomes.

At the same time, relatively little is known about how different support systems shape OSS self-efficacy during participation. Summer of Code participants simultaneously interact with multiple support providers, including schools, program organizers, and OSS communities. These actors differ substantially in their goals, resources, and proximity to day-to-day development activities. Schools may provide academic recognition and institutional encouragement; program organizers may offer procedural guidance and program-level resources; and OSS communities may provide technical mentorship, code review feedback, and collaborative support. Prior research has largely focused on community-related factors, such as mentorship and newcomer support \cite{balali2018newcomers,tan2023understanding}, while offering limited understanding of how different support systems compare in shaping students’ confidence, learning experiences, and contribution outcomes. Consequently, an important theoretical question remains unanswered: \textit{which forms of support are most closely associated with students' successful participation in OSS summer programs, and through what mechanisms do these effects emerge?}

To address this gap, we integrate Organizational Socialization Theory (OST) \cite{van1977toward} and Social Cognitive Theory (SCT) \cite{heffernan1988social} to develop a sequential explanatory model linking environmental support, psychological mechanisms, and participation outcomes. Specifically, we conceptualize school support, program support, and community support as distinct forms of environmental scaffolding; OSS self-efficacy as the key psychological mechanism; and actual contribution and perceived learning as two complementary participation outcomes. By examining the theoretically proposed pathway from environmental support to self-efficacy and subsequently to outcomes, this study moves beyond direct-effect explanations and provides a theoretically grounded account of how support systems are translated into successful OSS participation. Accordingly, this study addresses the following research questions:

\begin{itemize}
\item \textbf{RQ1: Environmental Associations:} \textit{How are multidimensional support systems (program support, community support, and school support) associated with students’ OSS self-efficacy in OSS summer programs?}
\item \textbf{RQ2: Behavioral Driver:} \textit{To what extent is OSS self-efficacy associated with students’ participation outcomes, including actual contribution and perceived learning?}
\item \textbf{RQ3: Mediation Mechanism:} \textit{Does OSS self-efficacy mediate the relationship between multidimensional support and students’ participation outcomes?}
\end{itemize} 

To answer these questions, we adopt a sequential explanatory mixed-methods design. We first apply Partial Least Squares Structural Equation Modeling (PLS-SEM) to survey data collected from 149 computing students participating in six OSS summer programs. We then conduct a thematic analysis of participants’ open-ended responses to explain and contextualize the quantitative findings. Our results reveal that community support is positively associated with OSS self-efficacy, whereas neither program support nor school support exhibits significant associations. We further find that OSS self-efficacy is positively associated with both actual contribution and perceived learning and mediates the relationship between community support and these outcomes. Qualitative findings provide additional explanations for these patterns: participants describe community support as deeply embedded in day-to-day development activities through mentorship, feedback, and collaborative problem solving; program support as largely procedural and administrative; and school support as offering limited OSS-specific recognition or technical guidance. Together, these findings suggest that support systems positioned closest to the realities of OSS development play the most important role in shaping students’ confidence and success.

This study makes three contributions. First, it extends OSS participation research by shifting attention from participation intention to contribution outcomes in intensive OSS contribution settings. Second, it develops and empirically validates a theoretically grounded mechanism linking multidimensional support systems, OSS self-efficacy, and participation outcomes. Third, it provides evidence-based implications for educators, OSS communities, and program organizers seeking to design support structures that more effectively foster student contribution and learning.

\section{Background and Related Work}

\subsection{Motivations and Barriers in General OSS Participation}
Research has examined both the motivations and barriers associated with individual engagement in OSS communities. Prior studies identify diverse motivations, including intrinsic drivers such as enjoyment and intellectual stimulation, pragmatic and learning-oriented goals related to skill development and personal use, and extrinsic incentives such as career advancement and financial rewards \cite{alexander2002working,lerner2002some,lakhani2003hackers,hertel2003motivation,roberts2006understanding,shah2006motivation}. Self-determination theory further indicates that extrinsic motivation varies in autonomy depending on the extent of internalization \cite{ryan2000self}. In OSS participation, reciprocity and reputation-related motives have been characterized as internalized extrinsic motivation \cite{von2012carrots}. Beyond these motives, OSS participation is also shaped by social and community contexts, including belonging and contributor identity \cite{hertel2003motivation,shah2006motivation,gerosa2021shifting}. In educational settings, it is further viewed as a form of authentic learning that builds technical confidence and exposes students to real-world software development \cite{pinto2019training,santos2025exploring,he2023open}.

Prior work has documented several barriers to effective participation, including insufficient documentation, unclear workflows, limited mentor availability, difficulty identifying entry tasks, and communication challenges with maintainers. These barriers span technical, procedural, and social dimensions \cite{steinmacher2015social,balali2018newcomers}. Student-focused studies further highlight that perceived difficulty, lack of guidance, and uncertainty about how to begin can hinder OSS engagement \cite{santos2025exploring}.

\subsection{Studies on OSS Summer Programs}

OSS summer programs are structured student participation programs with fixed timelines, mentor support, evaluation milestones, and defined deliverables, making participation more time-bound and outcome-oriented than typical OSS newcomer engagement \cite{silva2020google}.

Silva et al. found that students often join GSoC for work experience, resume building, stipends, and exposure to OSS projects, rather than long-term community commitment \cite{silva2020google}. Prior work has also shown that OSS Summer programs can generate substantial short-term and post-program contribution activity \cite{silva2017long}. In scientific software communities, such programs have been shown to support feature development, mentoring, and onboarding, while also introducing challenges in project selection and mentor coordination \cite{trainer2014community,trainer2014big}.

However, less is known about how motivated and selected students translate initial participation into sustained contribution and learning during the program period. The ``intention–behavior gap'' in psychology suggests that strong initial intentions do not necessarily lead to corresponding behavioral outcomes \cite{webb2006does}. In OSS summer programs, this gap is particularly relevant, as initial motivation and selection criteria alone may not guarantee successful contribution or completion. This motivates further investigation into how different forms of support help students bridge this gap and achieve effective participation outcomes.

\subsection{Theoretical Frameworks}
To address the above gap, this study draws on Organizational Socialization Theory (OST) and Social Cognitive Theory (SCT).

\subsubsection{Organizational Socialization Theory (OST)}
OST defines socialization as the process through which newcomers acquire the knowledge, norms, values, roles, and behaviors needed to participate as members of an organization \cite{van1977toward}. Van Maanen and Schein emphasized that newcomers do not become effective members automatically, rather, they need to learn how the organization works, what behaviors are expected, and how to interpret their role within the organizational setting \cite{van1977toward}. Subsequent research further shows that socialization is closely related to newcomer adjustment, including role clarity, social acceptance, and confidence in performing required tasks \cite{bauer2007newcomer}.

OST’s core concern with newcomer adjustment is relevant to OSS participation. OSS communities are often decentralized and distributed, but newcomers still need to learn community norms, contribution procedures, communication expectations, and accepted technical practices. In OSS summer programs, this adjustment process becomes more compressed and structured because students must adapt within fixed timelines and evaluation milestones. OST therefore provides a theoretical background for understanding OSS summer programs as temporary but organized environments in which students need to reduce uncertainty and learn how to participate effectively.

\subsubsection{Social Cognitive Theory (SCT)}
SCT explains human functioning as a reciprocal interaction among personal factors, behavior, and environmental conditions \cite{heffernan1988social}. Within SCT, self-efficacy is a central construct. Bandura defines self-efficacy as an individual’s belief in their capability to organize and execute the actions required to achieve desired outcomes \cite{bandura1977self}. Self-efficacy is shaped by experiences such as successful performance, observing others, receiving encouragement, and interpreting difficulties, and it influences how much effort individuals invest and how long they persist when facing challenges \cite{bandura1977self,compeau1995computer}.

This theoretical perspective has been used in educational and computing contexts. In education, self-efficacy is associated with motivation, persistence, and learning engagement \cite{zimmerman2000self}. In computing research, computer self-efficacy has been used to explain individuals’ confidence in performing technology-related tasks and adapting to computing environments \cite{compeau1995computer}. In OSS summer programs, students must work with unfamiliar codebases, interact with mentors and maintainers, respond to feedback, and solve technical problems under time constraints. SCT therefore offers a background for understanding why students with similar initial motivation may differ in their ability to sustain participation and achieve meaningful learning or contribution outcomes.

\section{Methodology}
In the following sections, we present our methodology from theoretical modeling to empirical analysis. We first introduce the research model and hypotheses (Section~\ref{sec:hypotheses}), followed by the operationalization of constructs into survey instruments (Section~\ref{sec:survey}). We then describe the research context and data collection process (Section~\ref{sec:data}). Finally, we present the PLS-SEM approach for hypothesis testing and the qualitative thematic analysis for interpreting participants' experiences (Section~\ref{sec:analysis}).

\subsection{Hypotheses Development and Model Construction}
\label{sec:hypotheses}
This study integrates OST \cite{van1977toward} and SCT \cite{bandura1977self} to construct the research model. First, OST emphasizes that newcomers need structure, guidance, and socialization to reduce uncertainty and adapt to a new participation environment \cite{van1977toward,bauer2007newcomer}. In OSS summer programs, students enter a temporary but structured environment shaped by formal program arrangements, OSS community practices, and school contexts \cite{silva2020google}. Accordingly, this study conceptualizes multidimensional support as three dimensions: program support, community support, and school support.

Program support refers to the formal arrangements embedded in OSS summer programs, such as rules, timelines, task structures, selection procedures, and evaluation mechanisms \cite{silva2020google,van1977toward,bauer2007newcomer,eisenberger1986perceived}. Community support refers to the social and technical assistance students receive from mentors, maintainers, and other OSS community members \cite{steinmacher2015social,balali2018newcomers,steinmacher2021being,feng2024guiding}. School support refers to the institutional encouragement, recognition, preparation, and resources provided by students’ universities or educational institutions \cite{pinto2019training,he2023open,braught2018multi}. These three forms of support represent distinct but related sources of environmental scaffolding for students’ participation in OSS summer programs.

Second, SCT suggests that environmental conditions are related to individuals’ capability beliefs, especially self-efficacy \cite{bandura1977self,heffernan1988social}. In this study, OSS self-efficacy refers to students’ belief in their capability to understand OSS project requirements, solve technical problems, communicate with mentors or maintainers, and produce acceptable contributions in OSS summer programs \cite{compeau1995computer,zimmerman2000self}.

Based on the combined logic of OST and SCT, the three support dimensions are expected to be positively associated with OSS self-efficacy. Program support may clarify procedures, expectations, and timelines, thereby reducing students’ uncertainty about how to participate \cite{silva2020google,van1977toward,bauer2007newcomer}. Community support may provide technical guidance, timely feedback, documentation, and an inclusive climate that helps students navigate OSS contribution \cite{steinmacher2015social,balali2018newcomers,steinmacher2021being,feng2024guiding}. School support may offer institutional recognition, preparation, and peer-based reinforcement, which may further strengthen students’ confidence in handling OSS-related tasks \cite{pinto2019training,he2023open,braught2018multi}. Therefore, we propose:

\begin{itemize}
\item \textit{\textbf{H1a---c. External support (Program, Community, School) is positively associated with OSS self-efficacy.}}
\end{itemize}

We next focus on the relationship between OSS self-efficacy and students’ participation outcomes. In this study, participation outcomes are understood as two dimensions: actual contribution and perceived learning. Actual contribution refers to students’ realized contribution performance in OSS summer programs, such as merged PRs and final program results \cite{silva2020google,bandura1977self}. Perceived learning refers to students’ subjective assessment of the learning gains obtained through participation, including improvements in technical ability, understanding of OSS collaboration, problem-solving ability, and engineering professionalism \cite{pinto2019training,he2023open,zimmerman2000self,trinkenreich2021pots}.
According to SCT, self-efficacy is closely related to individuals’ effort, persistence, and responses to difficult tasks \cite{bandura1977self,heffernan1988social}. Educational research also links self-efficacy to motivation and deeper learning engagement \cite{zimmerman2000self}. This logic is relevant to OSS summer programs, where students must complete technically demanding tasks under time constraints \cite{silva2020google,steinmacher2015social,balali2018newcomers,steinmacher2021being}.

For actual contribution, students with higher OSS self-efficacy are more likely to persist when facing technical setbacks. Because they believe they can understand project requirements, solve technical problems, and produce acceptable contributions, they are less likely to give up during the contribution process. As a result, they are more likely to complete contribution tasks and achieve stronger contribution performance.

For perceived learning, students with higher OSS self-efficacy are more likely to believe that OSS-related problems can be solved through sustained effort. This belief may encourage deeper cognitive engagement, including examining code logic, consulting documentation, and debugging problems. Such engagement may support deeper knowledge acquisition and skill internalization, leading to stronger perceived learning gains. Therefore, we propose:
\begin{itemize}
\item \textit{\textbf{H2a---b. OSS self-efficacy is positively associated with actual contribution (perceived learning).}}
\end{itemize}

Building on H1 and H2, we further suggest a mediating role of OSS self-efficacy. From the perspective of OST, program support, community support, and school support provide external scaffolding to students participating in OSS summer programs \cite{van1977toward,zimmerman2000self}. From the perspective of SCT, these external conditions may be internalized as efficacy beliefs, which are then associated with students’ persistence, engagement, and task performance \cite{bandura1977self,heffernan1988social,zimmerman2000self}. Therefore, multidimensional support may not be directly converted into participation outcomes. Instead, it may first shape students’ OSS self-efficacy, which is associated with actual contribution and perceived learning.

For actual contribution, OSS self-efficacy may serve as the mechanism through which external support is translated into sustained contribution effort. By strengthening students’ confidence in handling OSS-related tasks, program, community, and school support may help them persist through difficulties and complete contribution tasks. Accordingly, we propose:

\begin{itemize}
\item \textit{\textbf{H3a---c. OSS self-efficacy mediates the relationship between external support (program, community, school) and actual contribution.}}
\end{itemize}

For perceived learning, OSS self-efficacy may serve as the mechanism through which external support is translated into deeper cognitive engagement. Students who internalize support as stronger capability beliefs may be more likely to engage with complex project problems and internalize technical knowledge, leading to stronger perceived learning. Accordingly, we propose:
\begin{itemize}
\item \textit{\textbf{H3d---f. OSS self-efficacy mediates the relationship between external support (program, community, school) and perceived learning.}}
\end{itemize}

\begin{figure}[t]
    \centering
    \includegraphics[width=0.95\linewidth]{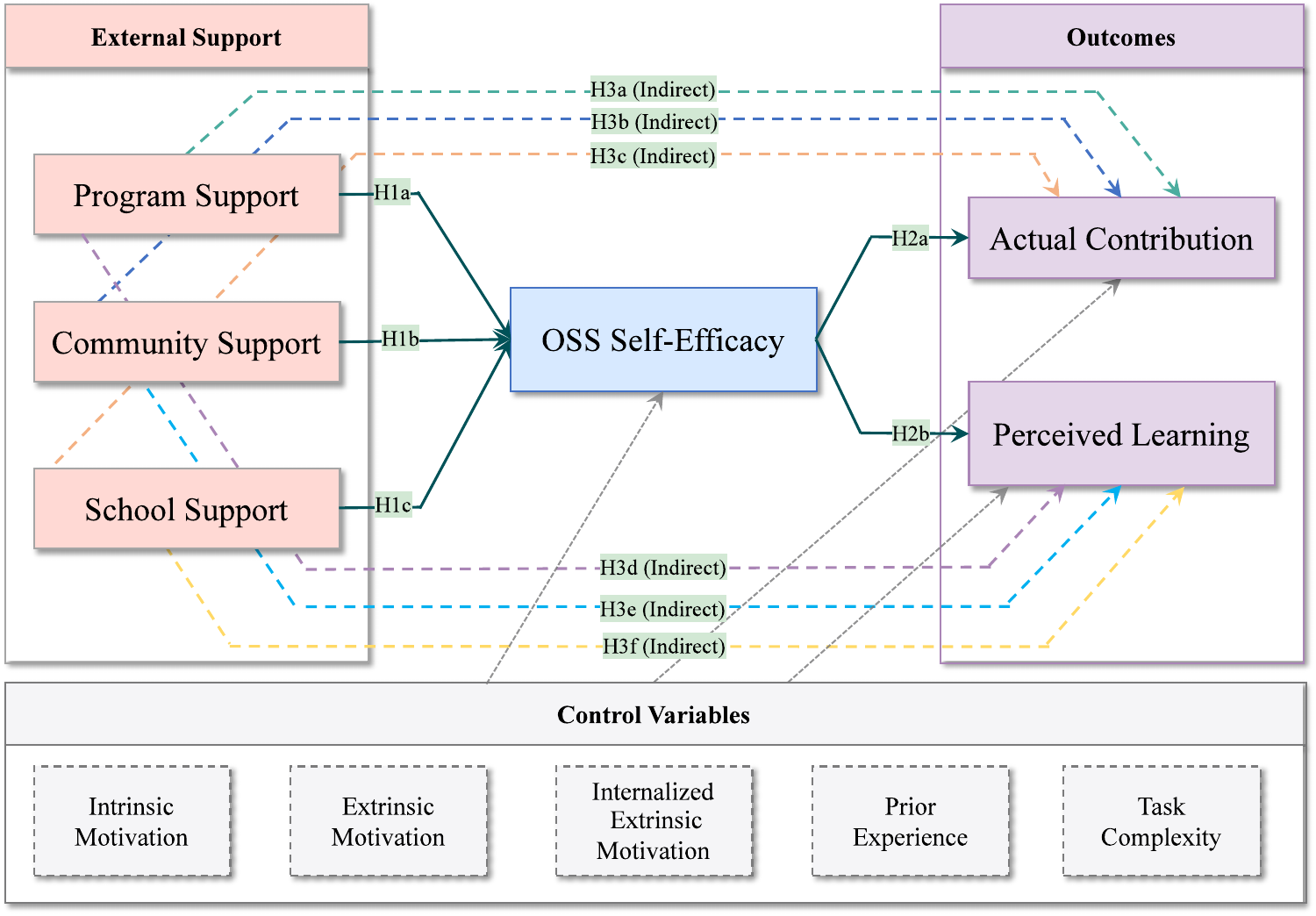}
    \caption{Research Model and Hypotheses}
    \label{fig:model}
\end{figure}

Based on these hypotheses, we constructed the research model shown in Fig.~\ref{fig:model}.
The model includes program support, community support, and school support as exogenous constructs, OSS self-efficacy as the mediating construct, and actual contribution and perceived learning as outcome constructs. Control variables, including intrinsic motivation, internalized extrinsic motivation, extrinsic motivation, prior experience, and task complexity, are also included to account for alternative explanations of participation outcomes.

The model consists primarily of reflective latent constructs, including program support, community support, school support, OSS self-efficacy, and perceived learning. These constructs are modeled reflectively because their indicators are assumed to represent manifestations of the same underlying latent concept and are therefore expected to covary \cite{jarvis2003critical}. By contrast, actual contribution is specified as a composite outcome construct represented by two indicators: merged PRs and final program result. These indicators reflect distinct but complementary aspects of contribution performance and are not assumed to be interchangeable in the same way as reflective items.

\subsection{Survey Design and Measurement}
\label{sec:survey}
To empirically examine the hypotheses proposed in Section~\ref{sec:hypotheses}, we designed a structured questionnaire to operationalize the constructs in the research model. The survey instrument was developed based on prior literature on OSS participation, newcomer barriers, mentoring and community support, organizational support, self-efficacy, OSS education, and OSS contribution outcomes \cite{pinto2019training,silva2020google,von2012carrots,lakhani2003hackers,steinmacher2015social,balali2018newcomers,zimmerman2000self,steinmacher2021being,feng2024guiding,he2023open,eisenberger1986perceived,compeau1995computer,bauer2007newcomer,trinkenreich2021pots}. We adapted these constructs to the specific context of OSS summer programs, where students participate under formal timelines, mentorship arrangements, and expected deliverables.

The questionnaire asked respondents to answer based on their most recent accepted OSS summer program experience. The final questionnaire contained 44 closed-ended items and two optional open-ended questions, with additional optional fields for contribution-link verification and contact information. It consisted of five main sections: background information, multidimensional support, cognition and motivation, participation outcomes, and demographic information. %
Unless otherwise noted, perceptual constructs were measured using five-point Likert-scale items ranging from 1 (``strongly disagree'') to 5 (``strongly agree'').

\begin{table*}[t]
\caption{Questionnaire Structure and Measurement Design}
\label{tab:survey_measurement}
\centering
\scriptsize
\setlength{\tabcolsep}{3pt}
\renewcommand{\arraystretch}{1.1}
\begin{tabular}{p{2.8cm} p{2.6cm} p{2.6cm} p{6cm} p{2.3cm}}
\hline
\textbf{Section} & \textbf{Construct / Variable} & \textbf{Role in Model} & \textbf{Items} & \textbf{Hypotheses}\\
\hline

\multirow{3}{2.8cm}{Background information}
& Program type & Context variable & Most recent accepted OSS summer program & Descriptive statistics \\
\cline{2-5}
& Prior experience & Control variable & Previous OSS summer program experience & Control variable \\
\cline{2-5}
& Task complexity & Control variable & Perceived technical complexity of the assigned task & Control variable \\
\hline

\multirow{10}{2.8cm}{Multidimensional support}
& Program support & Exogenous construct & 8 items covering task categorization, rule transparency, process simplicity, timeline clarity, selection criteria, training resources, feedback channels, and completion certification & H1a, H3a, H3d \\
\cline{2-5}
& Community support & Exogenous construct & 8 items covering mentor responsiveness, mentor capability, documentation, inclusive climate, code review, member support, communication channels, and newcomer-friendly tasks & H1b, H3b, H3e \\
\cline{2-5}
& School support & Exogenous construct & 8 items covering credit recognition, scholarship or recommendation linkage, teacher encouragement, curricular preparation, peer support, campus technical climate, internship substitution, and infrastructure support & H1c, H3c, H3f \\
\hline

\multirow{6}{2.8cm}{Cognition and motivation}
& OSS self-efficacy & Mediating construct & 4 items covering confidence in understanding project code, solving technical problems, communicating with mentors, and producing acceptable contributions & H1, H2, H3 \\
\cline{2-5}
& Intrinsic motivation & Control variable & Interest in programming and problem solving & Control variable \\
\cline{2-5}
& Internalized extrinsic motivation & Control variable & Reciprocity and reputation-related motivation & Control variable \\
\cline{2-5}
& Extrinsic motivation & Control variable & Financial reward and resume-related motivation & Control variable \\
\hline

\multirow{5}{2.8cm}{Participation outcomes}
& Actual contribution & Outcome construct & 2 self-reported indicators: number of merged PRs and final program result & H2a, H3a--H3c \\
\cline{2-5}
& Perceived learning & Outcome construct & 4 items covering perceived improvement in technical ability, OSS collaboration understanding, problem-solving ability, and engineering professionalism & H2b, H3d--H3f \\
\hline

Demographic information
& Demographic variables & Sample description & Gender, age, education stage, and major background & Descriptive statistics \\
\hline

\multirow{2}{2.8cm}{Open-ended feedback}
& Continued participation and support improvement & Supplementary qualitative feedback & Optional comments on future OSS participation and desired support improvements & Interpretation support \\
\hline

\end{tabular}
\end{table*}

Table~\ref{tab:survey_measurement} summarizes the questionnaire structure and the correspondence between survey measures and the hypotheses in the research model. Most perceptual constructs in the model, including program support, community support, school support, OSS self-efficacy, and perceived learning, were measured using Likert-scale items adapted from prior studies. %
Specifically, program support items were informed by work on OSS summer programs, organizational socialization, and perceived organizational support \cite{silva2020google,van1977toward,zimmerman2000self,eisenberger1986perceived}. Community support items were adapted from studies on OSS newcomer barriers, mentoring, and community support \cite{steinmacher2015social,balali2018newcomers,steinmacher2021being,feng2024guiding}. School support items drew on prior work on OSS education and university-based OSS onboarding \cite{pinto2019training,he2023open,braught2018multi}. OSS self-efficacy items were adapted from self-efficacy research in computing and educational contexts \cite{bandura1977self,compeau1995computer,bauer2007newcomer}. Perceived learning items reflected students' self-assessed technical and professional growth through OSS participation \cite{pinto2019training,he2023open,bauer2007newcomer,trinkenreich2021pots}.

Actual contribution was represented by self-reported objective or semi-objective indicators, including the number of merged PRs and the final program result. Respondents could also optionally provide a public repository or review link for contribution verification. The questionnaire also collected prior experience, task complexity, and three types of motivation (intrinsic, internalized extrinsic, and extrinsic) as control variables, because the study focuses on the role of external support systems after students have already entered OSS summer programs.

Before formal distribution, we conducted a pilot study with 8 participants who had prior experience participating in OSS summer programs. Based on their feedback, several questionnaire items were revised to improve wording clarity, reduce ambiguity, and shorten completion time. The pilot participants were not included in the final analysis.

The study protocol and questionnaire were reviewed and approved by the institutional ethics committee of our University before data collection. Participants completed the questionnaire voluntarily after being informed of the study purpose, anonymity, and data-use scope.

\subsection{Data Collection}
\label{sec:data}

The data were collected through an online questionnaire administered between December 2025 and the end of February 2026. The survey targeted students who had participated in OSS summer programs, including Google Summer of Code (GSoC), Open Source Promotion Plan (OSPP), GitLink Code Camp (GLCC), and related ``Summer of Code'' or ``Summer Camp'' initiatives. These programs were selected because they are visible and representative OSS summer programs with different regional scopes, while sharing a common structure of project application, mentor-based development, fixed timelines, and expected deliverables. GSoC is widely recognized as one of the most popular and prestigious global programs for introducing new contributors to OSS development through mentored programming projects. OSPP is a summer open-source program in which students apply for community projects, communicate with mentors, and submit PRs and project reports during the development period. GLCC is a student-oriented summer programming activity that connects students with real OSS projects, mentors, and open-source communities. These shared features make them suitable contexts for examining how multidimensional support is associated with students' OSS self-efficacy and participation outcomes.

The survey was distributed mainly through email invitations and group chats relevant to OSS communities, university networks, and student circles. Respondents were asked to answer based on their most recent accepted OSS summer program experience. In total, 173 responses were collected.
After data screening, the final valid sample consisted of 149 responses. Responses were excluded if they were incomplete, clearly invalid, duplicated, failed the attention-check question, or did not match the target population of the study \cite{meade2012identifying}. Because the present research relies on structural modeling and requires usable responses for all focal constructs, only valid and sufficiently complete cases were retained for the final analysis \cite{little2019statistical}.

Table~\ref{tab:demographics} summarizes the respondent demographics and sample characteristics. The sample covered participants from several major OSS summer programs and reflected a diverse range of educational levels and task complexities. Most respondents were undergraduate or graduate students from computing-related disciplines.

\begin{table}[t]
\caption{Respondent Demographics and Sample Characteristics (N=149)}
\label{tab:demographics}
\centering
\scriptsize
\setlength{\tabcolsep}{4pt}
\renewcommand{\arraystretch}{1}
\begin{tabularx}{\columnwidth}{>{\raggedright\arraybackslash}Xrr}
\hline
\textbf{Category} & \textbf{N} & \textbf{Percentage} \\
\hline

\multicolumn{3}{c}{\textbf{Program Type}} \\
\hline
Open Source Promotion Plan (OSPP) & 50 & 33.6\% \\
Google Summer of Code (GSoC) & 49 & 32.9\% \\
OpenAtom Open Source Competition & 14 & 9.4\% \\
GitLink Code Camp (GLCC) & 14 & 9.4\% \\
Tencent Rhino-Bird Open Source Talent Training Program & 13 & 8.7\% \\
CCF Open Source Innovation Competition & 7 & 4.7\% \\
Other & 2 & 1.3\% \\
\hline

\multicolumn{3}{c}{\textbf{Prior Experience}} \\
\hline
Yes & 65 & 43.6\% \\
No & 84 & 56.4\% \\
\hline

\multicolumn{3}{c}{\textbf{Task Complexity}} \\
\hline
Beginner / Basic & 38 & 25.5\% \\
Intermediate & 86 & 57.7\% \\
Advanced / Challenging & 25 & 16.8\% \\
\hline

\multicolumn{3}{c}{\textbf{Gender}} \\
\hline
Male & 127 & 85.2\% \\
Female & 14 & 9.4\% \\
Other / Prefer not to disclose & 8 & 5.4\% \\
\hline

\multicolumn{3}{c}{\textbf{Age}} \\
\hline
Under 18 & 1 & 0.7\% \\
18--23 & 114 & 76.5\% \\
24 and above & 34 & 22.9\% \\
\hline

\multicolumn{3}{c}{\textbf{Education Level}} \\
\hline
Lower-year undergraduate & 11 & 7.4\% \\
Upper-year undergraduate & 72 & 48.3\% \\
Master's / PhD student & 54 & 36.2\% \\
Other & 12 & 8.1\% \\
\hline

\multicolumn{3}{c}{\textbf{Major Background}} \\
\hline
Computer Science / Software Engineering & 118 & 79.2\% \\
Information Engineering / Automation / Electronic Information & 17 & 11.4\% \\
Other STEM fields & 7 & 4.7\% \\
Non-computing-related major & 7 & 4.7\% \\
\hline
\end{tabularx}
\end{table}

\subsection{Data Analysis Approach}
\label{sec:analysis}
To analyze the proposed model, we used SmartPLS version 4 \cite{smartpls4} to conduct Partial Least Squares Structural Equation Modeling (PLS-SEM). Following the standard PLS-SEM procedure, the analysis consisted of two stages \cite{hair2019use}. The first stage was to assess the soundness of the measurement of the latent constructs, that is, to evaluate the measurement model. The second stage was to evaluate the theoretical model and test the proposed hypotheses. The measurement model was assessed through tests of indicator reliability, internal consistency reliability, convergent validity, discriminant validity, and collinearity. Specifically, indicator reliability was examined through outer loadings; internal consistency reliability was assessed using Cronbach’s alpha and composite reliability \cite{cronbach1951coefficient}; convergent validity was evaluated using the average variance extracted (AVE) \cite{fornell1981evaluating}; and discriminant validity was assessed using the heterotrait–monotrait ratio (HTMT) \cite{henseler2015new}. For the composite outcome construct, we additionally examined collinearity and the contribution of indicators to the construct. The theoretical model was evaluated according to the significance and direction of the path coefficients, the explanatory power of the endogenous constructs, and the mediation effects of OSS self-efficacy. These statistics were obtained through a bootstrapping procedure with 5,000 resamples, in which a large number of random subsamples of the same size as the original sample were drawn with replacement \cite{hair2019use}. The model was estimated for each subsample, generating a sampling distribution that was used to derive standard errors and conduct statistical inference. Model fit was then assessed using the Standardized Root Mean Square Residual (SRMR) \cite{russo2021pls,hu1999cutoff}.

The analytical procedure was aligned with the three research questions. To answer RQ1, we examined the paths from program support, community support, and school support to OSS self-efficacy. To answer RQ2, we examined the effects of OSS self-efficacy on actual contribution and perceived learning. To answer RQ3, we tested the indirect effects of the three support dimensions on the two participation outcomes through OSS self-efficacy.

To contextualize the macro-level structural paths (especially counter-intuitive non-significant results), we supplement the PLS-SEM model with a qualitative investigation of the open-ended text feedback (Among the 149 respondents, 103 answered the continued-contribution question, 87 answered the support-improvement question). We followed Braun and Clarke's systematic thematic analysis framework \cite{braun2006using}. First, the first two authors independently analyzed and open-coded the raw textual data to capture localized developer frictions (e.g., rigid academic evaluation, lack of workflow tutorials). Second, these initial codes were iteratively grouped into higher-level sub-themes and consolidated into three overarching thematic categories: \textit{School Support Decoupling}, \textit{Rigid Program Management}, and \textit{Community Mentorship}. Finally, we interlocked each qualitative theme back onto its respective statistical pathway (detailed in Table~\ref{tab:thematic_analysis}) to achieve mixed-methods triangulation.

\section{Analysis and Results}
To answer our research questions, we evaluated the proposed model using PLS-SEM in SmartPLS 4. Following prior guidelines \cite{russo2021pls,hair2019use}, we first assessed the measurement model to verify whether the constructs were measured reliably and validly, and then examined the structural model to test the hypotheses. To further explain and contextualize the quantitative findings, we also conducted a qualitative analysis of participants’ open-ended responses.

\subsection{Measurement Model Evaluation}
We first validated the measurement model through tests of convergent validity, internal consistency reliability, discriminant validity, collinearity, and overall model fit.

Convergent validity evaluates the extent to which a set of manifest indicators belonging to the same latent construct share a high proportion of common variance \cite{hair2019use,fornell1981evaluating}. In this model, the focal support, self-efficacy, and learning constructs were specified as reflective latent variables, meaning that changes in the latent construct should be reflected in changes in the indicator variables \cite{jarvis2003critical}. We used two metrics to assess convergent validity: the average variance extracted (AVE) and the outer loading of each indicator on its construct. AVE indicates how much of the indicators’ variance is explained by the latent construct, and a value above 0.50 suggests adequate explainability \cite{hair2019use,fornell1981evaluating}. All of our focal reflective constructs exceeded this threshold, with AVE values ranging from 0.501 to 0.763. For outer loadings, a value of 0.708 is generally considered sufficient, while 0.60 is acceptable for exploratory research \cite{hair2019use}. We removed indicators that had outer loadings below 0.60. After this refinement, all retained indicators exceeded this lower threshold, with outer loadings ranging from 0.600 to 0.890. Specifically, the final model retained PS1--PS5 for Program Support, CS1 and CS3--CS8 for Community Support, SS1--SS6 and SS8 for School Support, and all four indicators for both OSS Self-Efficacy and Perceived Learning. PS6--PS8, CS2, and SS7 were excluded. The mapping between questionnaire items and indicator codes is provided in the replication package.

Internal consistency reliability evaluates whether the indicators within a construct consistently measure the same underlying concept. We assessed this using Cronbach’s alpha and composite reliability (CR) \cite{cronbach1951coefficient}. In general, values between 0.70 and 0.90 indicate satisfactory reliability, while values below 0.95 are also acceptable \cite{hair2019use}. Our results showed that all focal reflective constructs met this criterion. Cronbach’s alpha values ranged from 0.752 to 0.896, and composite reliability values ranged from 0.833 to 0.928.

Discriminant validity examines whether different constructs in the model are empirically distinct from one another. We assessed this using the heterotrait–monotrait ratio (HTMT), where values above 0.90 would indicate a potential problem \cite{henseler2015new}. All HTMT values in our model were below 0.90, with the highest value being 0.780 between Community Support and Program support. This result suggests that, although some constructs are related, they remain sufficiently distinct to be treated as separate concepts in the model.

We further assessed whether the indicators suffered from excessive collinearity using the variance inflation factor (VIF). Collinearity is problematic when indicators overlap too strongly, making estimates unstable; a commonly accepted cut-off is 5.0 \cite{russo2021pls,hair2019use}. In our model, all VIF values were below 3.0, indicating no serious collinearity issues.

Finally, we assessed model fit using the standardized root mean square residual (SRMR), where values below 0.08 indicate good fit \cite{hu1999cutoff}. The model achieved an SRMR of 0.078, suggesting an acceptable fit. Overall, the measurement model was sufficiently valid and reliable for hypothesis testing.

\subsection{Structural Model Evaluation}

After validating the measurement model, we evaluated the structural model to test the hypothesized relationships and the predictive capability of the theoretical model \cite{hair2019use}. In PLS-SEM, path coefficients can be interpreted as standardized regression coefficients, indicating the direction and strength of relationships between constructs. Table~\ref{tab:hypotheses_results} summarizes the results of the hypothesis testing, including the direct and indirect effects related to H1, H2, and H3.

Overall, the structural model revealed a differentiated pattern across the three support dimensions. Among the external support factors, only Community Support showed a significant positive relationship with OSS Self-Efficacy, whereas Program Support and School Support were not significantly associated with students’ efficacy beliefs. In addition, OSS Self-Efficacy significantly predicted both participation outcomes, namely Actual Contribution and Perceived Learning. The mediation analysis showed that OSS Self-Efficacy mediated the influence of Community Support on participation outcomes.

\begin{table}[t]
\centering
\caption{Standardized path coefficients ($B$), standard deviations (Std), confidence intervals (95\% CI), and p-values}
\label{tab:hypotheses_results}
\begin{threeparttable}
\scriptsize
\setlength{\tabcolsep}{2pt}
\renewcommand{\arraystretch}{1}
\begin{tabularx}{\columnwidth}{>{\raggedright\arraybackslash}Xcccc}
\toprule
 & $B$ & Std & 95\% CI & p-value \\
\midrule
\textbf{H1} & & & & \\
Program Support $\rightarrow$ OSS Self-Efficacy & -0.00 & 0.101 & (-0.201, 0.195) & 0.981 \\
Community Support $\rightarrow$ OSS Self-Efficacy & 0.27\sym{*} & 0.105 & (0.068, 0.475) & 0.009 \\
School Support $\rightarrow$ OSS Self-Efficacy & 0.08 & 0.058 & (-0.029, 0.197) & 0.190 \\
\addlinespace
\textbf{H2} & & & & \\
OSS Self-Efficacy $\rightarrow$ Actual Contribution & 0.36\sym{*} & 0.122 & (0.144, 0.619) & 0.003 \\
OSS Self-Efficacy $\rightarrow$ Perceived Learning & 0.37\sym{*} & 0.096 & (0.172, 0.551) & $<0.001$ \\
\addlinespace
\textbf{H3} & & & & \\
Program Support $\rightarrow$ OSS Self-Efficacy $\rightarrow$ Actual Contribution & -0.00 & 0.038 & (-0.078, 0.075) & 0.981 \\
Community Support $\rightarrow$ OSS Self-Efficacy $\rightarrow$ Actual Contribution & 0.10\sym{*} & 0.050 & (0.026, 0.231) & 0.050 \\
School Support $\rightarrow$ OSS Self-Efficacy $\rightarrow$ Actual Contribution & 0.03 & 0.024 & (-0.004, 0.100) & 0.259 \\
Program Support $\rightarrow$ OSS Self-Efficacy $\rightarrow$ Perceived Learning & -0.00 & 0.037 & (-0.067, 0.080) & 0.981 \\
Community Support $\rightarrow$ OSS Self-Efficacy $\rightarrow$ Perceived Learning & 0.10\sym{*} & 0.042 & (0.035, 0.202) & 0.017 \\
School Support $\rightarrow$ OSS Self-Efficacy $\rightarrow$ Perceived Learning & 0.03 & 0.023 & (-0.006, 0.091) & 0.224 \\
\bottomrule
\end{tabularx}
\begin{tablenotes}
\footnotesize
\item Coefficients marked with \sym{*} are statistically significant.
\end{tablenotes}
\end{threeparttable}
\end{table}

\subsubsection{RQ1: How are multidimensional support systems associated with students' OSS self-efficacy in OSS summer programs?}
We found partial support for RQ1. Among the three focal support dimensions, Community Support showed a significant positive association with OSS Self-Efficacy ($\beta = 0.274$, $p = 0.009$). With a positive path coefficient, we conclude that stronger perceived community support is associated with higher OSS Self-Efficacy. This means that an increase of one standard deviation in Community Support results in an increase of 0.274 standard deviations in OSS Self-Efficacy. This suggests that students' confidence in participating in OSS development was closely associated with their direct interactions with OSS communities, including mentor responsiveness, constructive code review, newcomer-oriented tasks, communication accessibility, and inclusive community climates.

Compared with the other support dimensions, Community Support also exhibited the strongest explanatory role in shaping efficacy beliefs. This indicates that students may rely more heavily on immediate social and technical feedback from OSS communities than on broader institutional arrangements when forming perceptions of their own contribution capability.

By contrast, Program Support did not show a significant relationship with OSS Self-Efficacy ($\beta = -0.002$, $p = 0.981$). Although program-level mechanisms such as clear timelines, transparent evaluation criteria, and training resources may reduce participation barriers, these structural arrangements alone may not directly enhance students’ confidence in making OSS contributions. Similarly, School Support was not significantly associated with OSS Self-Efficacy ($\beta = 0.077$, $p = 0.190$). While schools may provide foundational knowledge, peer encouragement, and supportive learning environments, such support appeared to play a less direct role in shaping students’ confidence within authentic OSS contribution contexts.

Taken together, the results suggest that OSS Self-Efficacy is influenced more strongly by situated community interactions and hands-on collaborative experiences than by formal institutional or organizational support mechanisms.

\subsubsection{RQ2: To what extent does OSS self-efficacy predict students’ participation outcomes, including actual contribution and perceived learning?}
We found strong support for RQ2. OSS Self-Efficacy was positively associated with both outcome variables. Specifically, the estimated paths from OSS Self-Efficacy to Actual Contribution ($\beta = 0.359$, $p = 0.003$) and Perceived Learning ($\beta = 0.366$, $p < 0.001$) were both positive and statistically significant. These results indicate that students with stronger confidence in their OSS contribution capabilities were more likely to achieve better contribution outcomes, such as merged PRs and stronger final program performance, while also reporting greater perceived learning gains throughout the program.

The comparable magnitudes of the two path coefficients further suggest that OSS Self-Efficacy contributes similarly to both behavioral outcomes (i.e., actual OSS contributions) and perceptual outcomes (i.e., perceived learning). Overall, the findings highlight OSS Self-Efficacy as an important psychological factor associated with successful participation in OSS summer programs.

\subsubsection{RQ3: Does OSS self-efficacy mediate the relationship between multidimensional support and students' participation outcomes?}
We found selective support for RQ3. OSS Self-Efficacy significantly mediated the relationship between Community Support and Perceived Learning ($\beta = 0.100$, $p = 0.017$), and showed a marginally significant mediation effect between Community Support and Actual Contribution ($\beta = 0.098$, $p = 0.050$). These findings suggest that community support contributed to participation outcomes primarily through strengthening students' OSS Self-Efficacy.

In contrast, neither Program Support nor School Support demonstrated significant indirect effects on Actual Contribution or Perceived Learning through OSS Self-Efficacy. This pattern indicates that OSS Self-Efficacy mainly functioned as a mediating mechanism for community-level support rather than for broader institutional or organizational support factors.

Overall, the mediation analysis highlights the central role of OSS community environments in shaping students' participation experiences and outcomes through OSS Self-Efficacy.

\subsubsection{Model predictive capability}
As shown in Table~\ref{tab:r2}, we further assessed the predictive capability of the structural model using the $R^2$ values of the endogenous constructs \cite{hair2019use}. The model explained 58.3\% of the variance in OSS Self-Efficacy, 45.2\% of the variance in Perceived Learning, and 29.7\% of the variance in Actual Contribution.

Following commonly used guidelines for interpreting $R^2$ values in PLS-SEM \cite{hair2019use}, the model demonstrated relatively strong explanatory power for OSS Self-Efficacy, moderate explanatory power for Perceived Learning, and acceptable explanatory power for Actual Contribution. The comparatively lower $R^2$ value for Actual Contribution is reasonable, as contribution performance in OSS contexts may also depend on factors beyond the scope of the current model, such as project complexity, prior technical experience, task availability, and individual time investment.

\begin{table}[t]
\centering
\scriptsize
\caption{$R^2$ values of endogenous constructs}
\label{tab:r2}
\begin{threeparttable}
\begin{tabular}{lc}
\toprule
Endogenous construct & $R^2$ \\
\midrule
OSS Self-Efficacy & 0.583 \\
Perceived Learning & 0.452 \\
Actual Contribution & 0.297 \\
\bottomrule
\end{tabular}
\end{threeparttable}
\end{table}

\subsubsection{Control Variables}
We also examined our data to determine whether the control variables could strengthen or weaken OSS Self-Efficacy and participation outcomes. We found that intrinsic motivation, internalized extrinsic motivation, prior experience, and task complexity were positively associated with OSS Self-Efficacy. We also found that task complexity was positively associated with Actual Contribution, whereas extrinsic motivation was negatively associated with Actual Contribution but positively associated with Perceived Learning. The remaining control-variable paths were not statistically significant. Table~\ref{tab:control_variables} reports the effects of the control variables.

\begin{table}[t]
\centering
\caption{Standardized path coefficients ($B$), standard deviations (Std), confidence intervals (95\% CI), and p-values for control variables}
\label{tab:control_variables}
\begin{threeparttable}
\scriptsize
\setlength{\tabcolsep}{2pt}
\renewcommand{\arraystretch}{1}
\begin{tabularx}{\columnwidth}{>{\raggedright\arraybackslash}Xcccc}
\toprule
 & $B$ & Std & 95\% CI & p-value \\
\midrule
\textbf{OSS Self-Efficacy} & & & & \\
IntrinsicMot $\rightarrow$ OSS Self-Efficacy & 0.37\sym{*} & 0.084 & (0.211, 0.536) & $<0.001$ \\
IntExtMot $\rightarrow$ OSS Self-Efficacy & 0.23\sym{*} & 0.078 & (0.084, 0.390) & 0.003 \\
ExtrinsicMot $\rightarrow$ OSS Self-Efficacy & 0.06 & 0.050 & (-0.036, 0.162) & 0.215 \\
Prior Experience $\rightarrow$ OSS Self-Efficacy & 0.23\sym{*} & 0.100 & (0.044, 0.437) & 0.020 \\
Task Complexity $\rightarrow$ OSS Self-Efficacy & 0.14\sym{*} & 0.054 & (0.046, 0.262) & 0.008 \\
\addlinespace
\textbf{Actual Contribution} & & & & \\
IntrinsicMot $\rightarrow$ Actual Contribution & -0.06 & 0.108 & (-0.278, 0.144) & 0.559 \\
IntExtMot $\rightarrow$ Actual Contribution & 0.03 & 0.092 & (-0.160, 0.203) & 0.715 \\
ExtrinsicMot $\rightarrow$ Actual Contribution & -0.24\sym{*} & 0.113 & (-0.452, -0.015) & 0.038 \\
Prior Experience $\rightarrow$ Actual Contribution & -0.19 & 0.168 & (-0.498, 0.166) & 0.257 \\
Task Complexity $\rightarrow$ Actual Contribution & 0.18\sym{*} & 0.079 & (0.036, 0.347) & 0.022 \\
\addlinespace
\textbf{Perceived Learning} & & & & \\
IntrinsicMot $\rightarrow$ Perceived Learning & 0.01 & 0.089 & (-0.166, 0.189) & 0.880 \\
IntExtMot $\rightarrow$ Perceived Learning & 0.09 & 0.088 & (-0.088, 0.252) & 0.303 \\
ExtrinsicMot $\rightarrow$ Perceived Learning & 0.18\sym{*} & 0.090 & (0.004, 0.350) & 0.048 \\
Prior Experience $\rightarrow$ Perceived Learning & -0.08 & 0.123 & (-0.333, 0.156) & 0.496 \\
Task Complexity $\rightarrow$ Perceived Learning & 0.03 & 0.067 & (-0.102, 0.166) & 0.631 \\
\bottomrule
\end{tabularx}
\begin{tablenotes}
\tiny
\item Coefficients marked with \sym{*} are statistically significant.
\end{tablenotes}
\end{threeparttable}
\end{table}

\subsection{Qualitative Contextualization of Scaffolding Pathways}
To gain granular, actionable insights into the divergent path coefficients observed in our structural model—specifically the highly significant role of Community Support ($H1b$) in contrast to the statistically non-significant effects of Program Support ($H1a$) and School Support ($H1c$)—we performed a systematic thematic analysis on the open-ended text feedback provided by participants who responded to the optional open-ended questions. This qualitative extension acts as a triangulation mechanism, allowing us to delve beneath the numerical averages and inspect the genuine structural frictions experienced by student newcomers. 

The emergent qualitative themes, specialized sub-themes, and typical anonymous quotes extracted from our coding process are comprehensively structured in Table~\ref{tab:thematic_analysis}. This systematic layout details why remote academic frameworks and generic administrative regulations fail to directly foster technical programming confidence, whereas highly proximal, situated community feedback actively thrives.

\begin{table*}[t]
\centering
\renewcommand{\arraystretch}{1} 
\scriptsize 
\caption{Thematic Coding of Open-Ended Responses on Scaffolding Pathways}
\label{tab:thematic_analysis}

\begin{tabularx}{\textwidth}{
    @{} %
    >{\raggedright\arraybackslash}p{1.5cm} 
    >{\raggedright\arraybackslash}p{3cm} 
    >{\raggedright\arraybackslash}X 
    >{\raggedright\arraybackslash}p{3cm}
    @{}
}
\toprule
\textbf{Theme} & \textbf{Sub-Theme} & \textbf{Exemplary Quote} & \textbf{Affected Path} \\
\midrule

\textbf{School Support \newline Decoupling} 
& Lack of Academic Merit \& Institutional Recognition 
& \textit{``The school does not care about these practices at all. The entire school atmosphere is to make everyone grind for grades and graduate recommendation.''} (\textit{S059})
& \textbf{H1c: School Support} \newline $\rightarrow$ OSS Self-Efficacy \newline $\beta=0.08$, $p=0.190$ \\
& Detachment from Curricular Internship Requirements 
& \textit{``I really wish my university had acknowledged it to fulfill the basic internship requirement. My university did not want to count this to the internship requirements in any way.''} (\textit{S148}) 
& \\

\midrule

\textbf{Rigid Program \newline Management} 
& Administrative Burden vs. Technical Onboarding Help 
& \textit{``I think organizers could provide training on basic skills, such as using Git and norms for submitting PRs.''} (\textit{S042})
& \textbf{H1a: Program Support} \newline $\rightarrow$ OSS Self-Efficacy \newline $\beta=-0.00$, $p=0.981$ \\
& Unmotivated and Forced Mentor Matchmaking 
& \textit{``Some mentors seemed to have taken on the role reluctantly, and their subsequent guidance was not very attentive.''} (\textit{S038}) 
& \\

\midrule

\textbf{Community \newline Mentorship} 
& High-Quality Feedback \& Inspiring Environments 
& \textit{``The atmosphere of the open-source community is very good, and the code quality is very high; it is simply a work of art. Here I can learn countless things that schools cannot teach.''} (\textit{S059})
& \textbf{H1b: Community Support} \newline $\rightarrow$ OSS Self-Efficacy \newline $\beta=0.27$, $p=0.009$ \\

\bottomrule

\end{tabularx}
\end{table*}

\section{Discussion} 
Our results show that community support is positively associated with OSS self-efficacy, which in turn is associated with both contribution and perceived learning. In contrast, program and school support show no significant indirect associations, highlighting the importance of support embedded in day-to-day OSS interactions.

\subsection{Community Support as the Primary Correlate of OSS Self-Efficacy} 
A key finding is that community support is the only support dimension significantly associated with OSS self-efficacy, aligning with Social Cognitive Theory's emphasis on mastery experience and verbal persuasion \cite{bandura1977self,compeau1995computer}. In OSS summer programs, mentor responsiveness, constructive code review, newcomer-oriented documentation, and an inclusive atmosphere directly interlock with whether students express confidence in contributing successfully \cite{steinmacher2015social}. Qualitative evidence further supports this pattern, showing that active repositories and high-quality codebases provide a direct learning environment where confidence and participation co-evolve (e.g., \textit{S059} in Table~\ref{tab:thematic_analysis}).

\subsection{Contextualizing the Non-Significant Pathways of Program and School Support} 

Program and school support do not show significant indirect associations with OSS self-efficacy. Although OSS summer programs provide structured timelines and onboarding support \cite{silva2020google}, qualitative findings suggest a mismatch between administrative structures and technical needs. Students report limited practical guidance for engineering tasks and inconsistent mentoring quality (e.g., \textit{S042} and \textit{S038} in Table~\ref{tab:thematic_analysis}).

School support similarly shows weak alignment with OSS participation outcomes. Universities often fail to recognize OSS work within formal evaluation systems, creating tensions between academic requirements and program participation (e.g., \textit{S059} and \textit{S148} in Table~\ref{tab:thematic_analysis}). These structural constraints may limit the extent to which institutional support is translated into day-to-day contribution confidence.

\subsection{OSS Self-Efficacy as a Bridging Mechanism Linking Support to Outcomes} 
The results suggest that OSS self-efficacy is a key bridging construct linking support to student outcomes within the proposed model. Students with higher OSS self-efficacy reported stronger actual contribution and higher perceived learning, consistent with prior work showing that self-efficacy strongly associates with persistence and learning engagement in demanding tasks \cite{bandura1977self,zimmerman2000self}. In OSS summer programs, students are usually selected and already motivated \cite{silva2020google}, yet they still vary in whether they sustain effort under technical uncertainty and time pressure. Our findings suggest that OSS self-efficacy helps explain this variance, supporting the view that success in OSS summer programs is multidimensional, manifesting as both contribution performance and educational growth \cite{pinto2019training,trinkenreich2021pots}. 

The mediation results are selective rather than universal. Community support shows significant indirect associations with both outcomes through OSS self-efficacy, whereas analogous indirect paths from program support and school support were not supported. This suggests that OSS self-efficacy primarily bridges support that is immediate, interactional, and task-relevant, which appears more readily internalized into efficacy beliefs than more distant or symbolic forms of support. 

\subsection{Implications and Future Research} 
These findings have practical implications for organizers, OSS communities, and universities. For organizers, transparent procedures should be accompanied by sustained human support, mentor accountability, and foundational technical tutorials (e.g., Git guidelines) to ease the onboarding process. For OSS communities, improving mentor preparation and communication responsiveness represents a practical priority for supporting student outcomes. For schools, academic institutions could bridge the institutional gap by integrating open-source practices into formal curricula and establishing explicit credit-recognition and scholarship mechanisms for OSS contributions.

Our cross-sectional design warrants strict caution against absolute causal claims; for instance, reverse-causality loops may exist where successful PR merging dynamically boosts subsequent self-efficacy. Thus, longitudinal designs are valuable to disentangle the temporal sequencing across different program stages. To address data constraints forced by privacy regulations, future studies could collaborate directly with program organizers to securely capture desensitized telemetry data, refining the measurement of actual contribution by incorporating richer indicators such as task-complexity-adjusted output or sustained post-program contribution \cite{trinkenreich2021pots}.

\section{Threats to Validity}

\subsection{Internal Validity}
Common method bias (CMB) may arise from relying on a single cross-sectional survey \cite{podsakoff2003common, tourangeau2000psychology}. To mitigate this, we embedded attention-check items within the survey and verified that all factor-level inner VIFs strictly remained below $3.0$, confirming CMB did not inflate our structural paths. Additionally, cross-sectional data limits absolute causal claims; for instance, successful contributions could dynamically boost subsequent self-efficacy. While our sequential paths are firmly grounded in theory (SCT and OST), future longitudinal designs are warranted to track their dynamic evolution.

\subsection{External Validity}
Our findings are based on $149$ student participants within selective, structured, and time-bounded OSS summer programs \cite{silva2020google}. Thus, the observed paths should not be generalized uncritically to general OSS contributors, long-term university-led OSS courses, or unstructured newcomer settings \cite{pinto2019training}. Self-selection bias may also exist if voluntary respondents differ systematically from non-respondents \cite{bethlehem2010selection}. Furthermore, our qualitative data serve as complementary triangulation rather than a standalone source of evidence. Accordingly, the non-significant effects of school and program support reflect the support practices implemented in the studied programs and may not generalize to alternative institutional support designs.

\subsection{Construct Validity and Privacy Constraints}
A key construct threat is that \textit{Actual Contribution} was measured using self-reported outcomes rather than repository telemetry data. Due to IRB and privacy requirements, we did not collect participants’ GitHub/GitLab identities. While repository telemetry would provide a more objective measure, participants reported salient outcomes (e.g., final evaluation results and merged PR counts) that are likely to be recalled accurately. Combined with qualitative triangulation, this helps mitigate potential measurement bias.

\section{Conclusion}
This study investigated the associations among multidimensional support environments and students' participation outcomes in OSS summer programs. Our findings indicate that community support is positively associated with both actual contribution and perceived learning through the mediation of OSS self-efficacy, whereas program and school support show no significant associations with OSS self-efficacy or onboarding outcomes.
These results highlight the distinct roles of different support sources and suggest that the effectiveness of support depends not only on its availability but also on how it is integrated into students' day-to-day OSS development. For programs, communities, and schools, improving student outcomes requires designing support that actively builds OSS self-efficacy through responsive mentoring, accessible documentation, and inclusive communication. By shifting the focus from participation intention to actual onboarding outcomes, this study extends the literature on OSS education and provides evidence-based guidance for designing more effective onboarding and mentorship practices in OSS summer programs.
To facilitate replication, we release the survey instrument, anonymized responses, item-to-code mapping, analysis scripts, final SmartPLS project files: \url{https://doi.org/10.6084/m9.figshare.34943785}.

\section{Acknowledgments}
This work is supported by the National Natural Science Foundation of China (Grant Nos. 62572030 and 92582204).

\balance
\bibliographystyle{IEEEtran}
\bibliography{reference}

\end{document}